# A selective pulse sequence for implementing associative memory on two qutrites via quantum annealing

I.S. Pichkovskiy[1], V.E. Zobov[1]

## Abstract

In this work, we examine the implementation of associative memory with quantum annealing on a system of two qutrits. In the perspective of a possible experiment, a system of two spins is assumed: an electron triplet $S = 1$ and a nitrogen nucleus $I = 1$ of NV center in diamond. We have found a sequence of selective rotation operators to create a time-dependent effective Hamiltonian for implement the algorithm. We derive formulas for obtaining selective and non-selective rotation operators using rectangular pulses of radio-frequency (RF) and microwave (MW) fields —for nuclear and electron spins, respectively. Computer programs have been written, numerical simulations performed, and optimal parameters determined. It has been established that significant errors arise during the implementation of long selective RF pulses—used to control nuclear spins—due to the effect of a non-resonant RF field on the electron spin. The resulting parasitic phase shift in the electron states can be reduced through the use of virtual Z-rotations.

## 1 Introduction

Coherent (multiple-pulse) magnetic resonance methods improved the capabilities of this method not only in studying the local properties of substances [1], but also in studying physical processes in complex systems that are important in thermodynamics, quantum information science, quantum computing, artificial intelligence and many other areas of science. They are based on the manipulation of interactions between magnetic moments (spins) using a sequence of coherent pulses of radio frequency (RF) or microwave (MW) fields. In this way, an effective (average) Hamiltonian with given (required) characteristics is engineered [2 - 8]. In this area, spin systems serve as a convenient object for studying regularities [9 - 12]. Most of the work is implemented out on $S = \frac{1}{2}$ spins, which represent two-level quantum elements – qubits [11, 12]. However, recently there has been a growing interest among researchers in quantum computing on quantum elements with a large number of levels [13]: with three – qutrits or, in the general case, $d$ levels – qudits. Such calculations have a number of advantages. For example, when using $n$ qudits instead of qubits, the Hilbert space (computational basis) will grow by a factor of $\left(\frac{d}{2}\right)^n$ [13 – 16].

Recently, we demonstrated theoretically that artificial intelligence tasks such as associative memory [17] or data clustering [18] can be solved using qutrits by slowly (adiabatic) changing the Hamiltonian over time (quantum annealing) [19 - 23]. Since in this method the system is in the ground state, it is less susceptible to noise. Then, in [24], we found a sequence of selective rotation operators to implement the data clustering algorithm. In [25] we found a sequence of RF pulses for modeling the experimental solution of this problem using magnetic resonance methods on a quantum processor of five qutrits represented by quadrupole nuclei with spins $S = 1$ and dipole-dipole interaction coupling. After applying the founded sequence to the spin system, the set of six data points will be grouped into three clusters based on the proximity of their properties.

In the present work, we will carry out this program for the implementation of an associative memory using two qutrits. Earlier in [19], associative memory was implemented using the experimental NMR method on two qubits $^1H$ and $^{13}C$ nuclei. Qutrits provide greater memory capacity than qubits with the same number of neurons in the network. As a physical system, we chose the NV center in diamond, in which the electron triplet of the vacancy spin $S = 1$ is the first qutrit, and the nitrogen nucleus with spin $I = 1$ is the second qutrit [26]. We will record and recall samples by means of an adiabatic change of the effective Hamiltonian over time (by means of quantum annealing) [19 - 23].

[1] I.S. Pichkovskiy
ipichkovsky@yandex.ru

V.E. Zobov[2]
rsa@iph.krasn.ru

Kirensky Institute of Physics, Federal Research Center KSC SB RAS

Interest in NV centers in diamond has increased recently due to their high decoherence time. This platform is considered as promising for building a quantum computer, along with other platforms [11]: neutral cold (Rydberg) atoms, ions in traps, superconductors, etc. More often, NV centers and the nuclei surrounding them are considered as a system of qubits. Less often as a system of qutrits. In the work cited above [26], an experimental study of quantum correlations between qutrits was carried out. Among the latest works on controlling qubits in diamond, we note the work [27]. In this work, from the three levels of two qutrits (NV-center-nitrogen), two levels were taken for two qubits. In the new work of these authors [28], seven qubits (NV-center-nitrogen-carbon) are controlled with high precision. In [29], an experiment with two NV centers was carried out. Work is underway to manage many NV centers.

In the presented work, we considered the control of a NV center in diamond for solving the problem of associative memory. The article consists of an introduction, three sections, and a conclusion. The second section provides a brief description of an associative memory based on a spin system, as well as an adiabatic quantum algorithm for its implementation. The third section discusses the control of a two-spin system using selective rotation operators and includes the optimization of parameters to reduce the number of computational iterations. The fourth section describes the implementation of selective and non-selective rotation operators using RF and MW pulses.

## 2 Associative memory using two qutrits via quantum annealing

Associative memory is a model or device that allows for the retrieval of information based on its partial or distorted content (rather than by a precise address) [30]. If an incomplete or noisy signal is provided as input, the system "recalls" and reconstructs the complete pattern—stored in its memory—that is closest to it. For his work on associative memory, Hopfield [31 - 33] was awarded the 2024 Nobel Prize. In the Hopfield artificial neural network, each binary neuron is represented as a spin $S = \frac{1}{2}$ and interacts with all other spins. The interactions between spins are described by the classical Ising model. In such a classical Hopfield network, the recorded samples (pattern) is stored in the constants of interactions between spins, which are chosen so that each remembered sample corresponds to its own minimum energy of the system with the same energy values. A recognizable pattern is fed to the input and lowers the energy of the minimum corresponding to the state to be remembered (or close to it).

Let's consider an artificial neural network of two neurons. To implement associative memory, the stored patterns must be encoded in the states of the quantum system. Let us take the spin $S = 1$ as a neuron, and as a computational basis we will use the basis of eigenfunctions of the spin projection operators onto the $Z$ axis. Each projection $m_i$ can take one of three values: 1, 0, -1. Let’s stored $p$ elements represented by $p$ quantum vectors $\left|\psi_\mu\right\rangle = \left|m_1^\mu, m_2^\mu\right\rangle$, where $\mu = 1, 2, ..., \mathrm{p}$. In the projection memorization method, patterns are stored in the memory Hamiltonian [19 - 21]:

$$H_{mem} = -\sum_{\mu=1}^{p} \left|\psi_\mu\right\rangle \left\langle\psi_\mu\right|, \tag{1}$$

where $\left|\psi_\mu\right\rangle \left\langle\psi_\mu\right|$ is the projector on the state $\left|\psi_\mu\right\rangle$. The ground state of this Hamiltonian is the superposition state:

$$\left|\Psi\right\rangle = \sum_{\mu=1}^{p} a_\mu \left|\psi_\mu\right\rangle, \tag{2}$$

where $a_\mu = a(m_1^\mu, m_2^\mu)$ are the amplitudes of the states $a_\mu = 1/\sqrt{p}$.

To solve the problem by means of quantum annealing, the system is initiated in the ground state of the initial Hamiltonian [23]. In our case, we took as such the Hamiltonian of interaction with a transverse field $h$:

$$H_{initial} = -h\left(S_1^x + S_2^x\right), \tag{3}$$

and its ground state takes the form:

$$\left\langle\Psi_0\right| = \left[\frac{1}{2}\left(1, \sqrt{2}, 1\right)\right]^{\otimes 2}. \tag{4}$$

This field decreases adiabatically over time in our case according to a linear law $s = \frac{t}{T}$, where $T$ is the duration of evolution. According to the quantum adiabatic theorem, the system will always remain in its ground state, but this ground state will be different at each time moment in accordance with the change in the Hamiltonian of the system:

$$H(s) = sH_{mem} + s\Gamma H_{prob} + s(1-s)H_{help} + (1-s)H_{initial}, \tag{5}$$

where $H_{probe} = -|\psi_{prob}\rangle\langle\psi_{prob}|$ is the probe (hint, stimulus) Hamiltonian, $\Gamma$ is a small constant, and $H_{help}$ is an auxiliary off-diagonal Hamiltonian introduced [17] to equalize the amplitudes $a_\mu$.

We placed three states into memory $|1,0\rangle$, $|0,1\rangle$ and $|-1,-1\rangle$, for which the memory Hamiltonian is [17]:

$$H_{mem} = -|1,0\rangle\langle 1,0| - |0,1\rangle\langle 0,1| - |-1,-1\rangle\langle -1,-1|, \tag{6}$$

and the auxiliary Hamiltonian:

$$\begin{aligned} H_{help} = &-|1,0\rangle\langle 0,1| - |1,0\rangle\langle -1,-1| - |0,1\rangle\langle 1,0| - \\ &-|0,1\rangle\langle -1,-1| - |-1,-1\rangle\langle 1,0| - |-1,-1\rangle\langle 0,1|. \end{aligned} \tag{7}$$

We seek the solution in the Heisenberg representation, using a discrete-time approximation $\left(s = \frac{t}{T} = \frac{q\Delta t}{N\Delta t}\right)$:

$$|\Psi\rangle = \hat{Q}\exp\left[-iT\int_0^1 H(s)ds\right]|\Psi_0\rangle \approx \prod_{q=0}^{N} U_q|\Psi_0\rangle = \prod_{q=0}^{N}\exp[-i\Delta tH]|\Psi_0\rangle, \tag{8}$$

where $\hat{Q}$ is the time ordering operator. The computation result $|\Psi\rangle$ is obtained as a superposition of states in the computational basis:

$$|\Psi\rangle = \sum_{m_1}\sum_{m_2} a(m_1,m_2)|m_1,m_2\rangle. \tag{9}$$

As a result of the adiabatic evolution of the system with Hamiltonian (5) at $\Gamma = 0$, the system will go into a superposition state (2). When adding a probe Hamiltonian as a hint (stimulus) in the form of a projector with one of the stored states (samples), the energy of this state in the effective Hamiltonian will drop by – $\Gamma$. The energies of other states will not change. In this way, the degeneracy is removed, the induced state becomes the ground state of the Hamiltonian, and the system passes into this state during adiabatic passage.

## 3 Control via selective rotation operators

Let us transform the result of the general form (8) into a form convenient for implementation. In formula (8), we write the evolution operator on a small interval $\Delta t$ in the Trotter-Suzuki approximation as a product of operators:

$$U_q = \exp\left[-\frac{i}{2}\Delta t(1-s)H_{initial}\right]\exp\left[-i\Delta t\left\{sH_{mem} + s(1-s)H_{help} + sH_{prob}\right\}\right]\exp\left[-\frac{i}{2}\Delta t(1-s)H_{initial}\right]. \tag{10}$$

The Hamiltonian $H_0 = sH_{mem} + s(1-s)H_{help}$ is diagonal in the basis of the quantum Fourier transform [12, 34]:

$$QFT = \begin{vmatrix}
1 & 0 & 0 & 0 & 0 & 0 & 0 & 0 & 0 \\
0 & \frac{1}{\sqrt{3}} & 0 & \frac{1}{\sqrt{3}} & 0 & 0 & 0 & 0 & \frac{1}{\sqrt{3}} \\
0 & 0 & 1 & 0 & 0 & 0 & 0 & 0 & 0 \\
0 & \frac{1}{\sqrt{3}} & 0 & \frac{e^{\frac{2i}{3}\pi}}{\sqrt{3}} & 0 & 0 & 0 & 0 & \frac{e^{-\frac{i}{3}\pi}}{\sqrt{3}} \\
0 & 0 & 0 & 0 & 1 & 0 & 0 & 0 & 0 \\
0 & 0 & 0 & 0 & 0 & 1 & 0 & 0 & 0 \\
0 & 0 & 0 & 0 & 0 & 0 & 1 & 0 & 0 \\
0 & 0 & 0 & 0 & 0 & 0 & 0 & 1 & 0 \\
0 & \frac{1}{\sqrt{3}} & 0 & \frac{e^{-\frac{i}{3}\pi}}{\sqrt{3}} & 0 & 0 & 0 & 0 & \frac{e^{\frac{2i}{3}\pi}}{\sqrt{3}}
\end{vmatrix}. \tag{11}$$

In this basis, the evolution operator with the Hamiltonian $\hat{H}_0 = QFTH_0QFT^{-1}$ will take the simpler form of a diagonal matrix with diagonal elements in index increase order:

$$[M_1, M_2, M_1, M_3, M_1, M_1, M_1, M_1, M_3], \tag{12}$$

where $M_1 = \exp\left[-\frac{i}{3}s\Delta t\right]$, $M_2 = \exp\left[-\frac{2}{3}is\Delta t(-4+3s)\right]$ and $M_3 = \exp\left[\frac{i}{3}s\Delta t(-1+3s)\right]$. As a result, formula (10) will take the form:

$$U_q = \exp\left[-\frac{i}{2}\Delta t(1-s)H_{initial}\right]QFT^{-1}\exp\left[-i\Delta t\hat{H}_0\right]QFT\exp\left[-i\Delta tsH_{prob}\right]\exp\left[-\frac{i}{2}\Delta t(1-s)H_{initial}\right]. \tag{13}$$

The operators in this product can be obtained via selective rotation operators. First, the selective operators, which change the population of selected states $k$ and $n$ [35, 36]:

$$\{\theta\}_{x(y)}^{k\leftrightarrow n} = \begin{vmatrix} \cos\left(\frac{\theta}{2}\right) & -ie^{-i\varphi}\sin\left(\frac{\theta}{2}\right) \\ -ie^{-i\varphi}\sin\left(\frac{\theta}{2}\right) & \cos\left(\frac{\theta}{2}\right) \end{vmatrix}, \tag{14}$$

where $\theta$ is the angle of rotation, $\varphi$ is the phase defining the axis of rotation. For rotation around the $X$ axis $\varphi = 0$, and $\varphi = \frac{\pi}{2}$ for rotation around the $Y$ axis. Formula (14) shows only the significant matrix elements that act on the selected levels $k$ and $n$. The remaining diagonal matrix elements are equal to 1, while the off-diagonal elements are equal to 0. Secondly, $Z$ rotations that change the phases of the selected states $k$ and $n$. This operator diagonal matrix is presented in a similar way:

$$\{\theta\}_{z}^{k\leftrightarrow n} = \begin{vmatrix} e^{-\frac{i}{2}\theta} & 0 \\ 0 & e^{\frac{i}{2}\theta} \end{vmatrix}. \tag{15}$$

The $QFT$ and $QFT^{-1}$ matrices were obtained using the approach presented in [35, 37]. In this approach, the matrix of the operator, for example (11), is multiplied on the right by the rotation operator (14): $\{\theta\}_{z}^{k\leftrightarrow n}QFT$. In this process, the levels $k$ and $n$ are chosen with selection rules set of transitions in such a way that the operation acts upon the lowest non-zero element in the first column. Next, we determine the values of the angles $\theta$ and $\varphi$ such that this element becomes equal to zero. Then, we repeat this procedure for the subsequent non-zero matrix elements on the lower subdiagonal until we obtain a diagonal matrix. We equate this diagonal matrix to the product of operators of the form (15), and obtain a system of equations for finding the rotation angles. Using the described approach, we will obtain the following formulas:

$$\begin{aligned} QFT^{-1} = {} & \{-\pi\}_{y}^{8\leftrightarrow 9}\{\pi\}_{y}^{7\leftrightarrow 8}\left\{\frac{\pi}{2}\right\}_{y}^{4\leftrightarrow 7}\{-\pi\}_{y}^{4\leftrightarrow 5}\left\{2\arctan\left(\sqrt{2}\right)\right\}_{y}^{2\leftrightarrow 5}\{-\pi\}_{y}^{4\leftrightarrow 7}\left\{-\frac{\pi}{2}\right\}_{x}^{4\leftrightarrow 5}\times \\ & \times\{-\pi\}_{y}^{7\leftrightarrow 8}\{-\pi\}_{y}^{5\leftrightarrow 8}\{-\pi\}_{y}^{8\leftrightarrow 9}\{-\pi\}_{z}^{6\leftrightarrow 9}\{-\pi\}_{z}^{5\leftrightarrow 8}\{-\pi\}_{z}^{4\leftrightarrow 7}\{\pi\}_{z}^{1\leftrightarrow 4}\{2\pi\}_{z}^{1\leftrightarrow 2}\{\pi\}_{z}^{2\leftrightarrow 3}, \end{aligned} \tag{16}$$

$$\begin{aligned} QFT = {} & \{-\pi\}_{y}^{8\leftrightarrow 9}\{-\pi\}_{y}^{7\leftrightarrow 8}\left\{\frac{\pi}{2}\right\}_{y}^{4\leftrightarrow 7}\{-\pi\}_{y}^{4\leftrightarrow 5}\left\{2\arctan\left(\sqrt{2}\right)\right\}_{y}^{2\leftrightarrow 5}\{-\pi\}_{y}^{4\leftrightarrow 7}\left\{\frac{\pi}{2}\right\}_{x}^{4\leftrightarrow 5}\times \\ & \times\{-\pi\}_{y}^{7\leftrightarrow 8}\{-\pi\}_{y}^{5\leftrightarrow 8}\{-\pi\}_{y}^{8\leftrightarrow 9}\{\pi\}_{z}^{6\leftrightarrow 9}\{\pi\}_{z}^{5\leftrightarrow 8}\{\pi\}_{z}^{4\leftrightarrow 7}\{-\pi\}_{z}^{1\leftrightarrow 4}\{-2\pi\}_{z}^{1\leftrightarrow 2}\{-\pi\}_{z}^{2\leftrightarrow 3}. \end{aligned} \tag{17}$$

The diagonal factors $\exp\left[-i\Delta t\hat{H}_0\right]$ and $\exp\left[-i\Delta ts\Gamma H_{prob}\right]$ of the evolution operator (13) are obtained as products of operators of the form (15). The evolution operator factor $\exp\left[-i\Delta t\hat{H}_0\right]$ takes the form:

$$\exp\left[-i\Delta t\hat{H}_0\right] = \{\theta_1\}_{z}^{1\leftrightarrow 4}\{\theta_2\}_{z}^{2\leftrightarrow 3}\{\theta_3\}_{z}^{3\leftrightarrow 6}\{\theta_4\}_{z}^{4\leftrightarrow 7}\{\theta_1\}_{z}^{5\leftrightarrow 8}\{\theta_2\}_{z}^{5\leftrightarrow 6}\{\theta_5\}_{z}^{8\leftrightarrow 9}, \tag{18}$$

where $\theta_1 = \frac{2}{3}s\Delta t - 2s\Delta t(1-s)$, $\theta_2 = 2\Delta ts(1-s)$, $\theta_3 = -\frac{2}{3}s\Delta t - 2s\Delta t(1-s)$, $\theta_5 = -\frac{4}{3}s\Delta t - 2\Delta ts(1-s)$, $\theta_4 = -\frac{2}{3}s\Delta t$.

In (13), we consider the factor $\exp\left[-i\Delta ts\Gamma H_{prob}\right]$ in two cases: during the recognition (retrieval) of patterns $|0,1\rangle$ or $|-1,-1\rangle$. Pattern $|1,0\rangle$ recognition is analogous to the case of recognition $|0,1\rangle$. For the case of recognition $|0,1\rangle$, $\exp\left[-i\Delta ts\Gamma H_{prob}\right]$ takes the form:

$$
\begin{aligned}
&\exp\left[-i\Delta t s\Gamma H_{prob}\right]=\{\theta_1\}_z^{1\leftrightarrow 2}\{\theta_2\}_z^{2\leftrightarrow 3}\{\theta_3\}_z^{3\leftrightarrow 6}\{\theta_4\}_z^{4\leftrightarrow 5}\times\\
&\times\{\theta_5\}_z^{5\leftrightarrow 6}\{\theta_6\}_z^{6\leftrightarrow 9}\{\theta_7\}_z^{7\leftrightarrow 8}\{\theta_8\}_z^{8\leftrightarrow 9},
\end{aligned}
\tag{19}
$$

where $\theta_1=\theta_7=\frac{2}{9}\Gamma s\Delta t$, $\theta_2=\theta_8=\frac{4}{9}s\Gamma\Delta t$, $\theta_3=\frac{2}{3}s\Gamma\Delta t$, $\theta_4=-\frac{16}{9}s\Gamma\Delta t$, $\theta_5=-\frac{14}{9}s\Gamma\Delta t$ и $\theta_6=-\theta_3$. For the case of pattern recognition $|-1,-1\rangle$, the rotation angles in formula (19) will take on different values: $\theta_1=\theta_4=\theta_7=\frac{2}{9}\Gamma s\Delta t$, $\theta_2=\theta_5=\theta_8=\frac{4}{9}\Gamma s\Delta t$, $\theta_3=\frac{2}{3}\Gamma s\Delta t$ and $\theta_6=\frac{4}{3}\Gamma s\Delta t$.

By substituting the derived products of the selective rotation operators into formulas (13) and (8), we obtain the required product of operators for implementing associative memory. (For the time being, we shall treat the factor in (13) — represented as an evolution operator with an initial Hamiltonian (3) as a product of ideal, non-selective rotation operators (29). We will retain it in the form of an effective Hamiltonian. Its expression in terms of the selective pulses of the actual system will be derived in the next section (29) – (32).) A computer program was written, and calculations were performed to determine the probabilities of detecting stored states (8) for various values of the parameters $T$, $h$, $\Gamma$ and $\Delta t$. The resulting dependencies on the parameters are shown in the figures.

In our previous works on associative memory [17], [34] we have already examined the dependence of the result from the parameters. In particular, using the perturbation theory (PT) method with a small parameter $x=\left(1-\frac{t}{T}\right)$, we obtained the following results for the amplitudes of the stored states in a system of two spins $S=1$ (qutrits).

1. Pattern recognition $|-1,-1\rangle$ with $\Gamma H_{prob}=-\Gamma|-1,-1\rangle\langle-1,-1|$:

$$
a(1,0)=a(0,1)=\frac{1}{\sqrt{3}}b_1+\frac{1}{\sqrt{6}}b_2,\quad a(-1,-1)=\frac{1}{\sqrt{3}}b_1-\frac{\sqrt{2}}{\sqrt{3}}b_2, \tag{20}
$$

$$
b_2=\frac{(1-i)h^2}{36}\sqrt{\frac{6\pi}{T}}-\frac{(1+i)}{18}\sqrt{6\pi T}\Gamma+\frac{\sqrt{2}h^2}{27}\Gamma,\ b_1=\sqrt{1-|b_2|^2} \tag{21}
$$

2. Pattern recognition $|0,1\rangle$ using $\Gamma H_{prob}=-\Gamma|0,1\rangle\langle 0,1|$:

$$
a(1,0)=\frac{1}{\sqrt{3}}(b_1+\frac{1}{\sqrt{2}}b_2)+\frac{1}{\sqrt{2}}b_3,\ a(0,1)=\frac{1}{\sqrt{3}}(b_1+\frac{1}{\sqrt{2}}b_2)-\frac{1}{\sqrt{2}}b_3,\ a(-1,-1)=\frac{1}{\sqrt{3}}b_1-\frac{\sqrt{2}}{\sqrt{3}}b_2. \tag{22}
$$

$$
b_2=(1-i)\frac{\sqrt{6\pi}h^2}{36\sqrt{T}}+(1+i)\frac{\sqrt{6\pi T}}{36}\Gamma-\frac{\sqrt{2}h^2}{54}\Gamma,\ b_3=-(1+i)\frac{\sqrt{2\pi T}}{12}\Gamma,\ b_1=\sqrt{1-|b_2|^2-|b_3|^2} \tag{23}
$$

The comparison performed showed that the PT results from Eqs. (20) – (23) are in good agreement with the results of numerical modeling for $\Delta t=0.01$ and $\Gamma\ll 1$. Now, we aim to obtain sequences of operators that are more amenable to experimental implementation. Therefore, we increased $\Delta t$, reduced the number of intervals in (8), and decomposed the evolution operator (10) using the Trotter-Suzuki formula. All these transformations can increase the error, which necessitated new numerical modeling.

Figure 1 shows the dependence of the probabilities of detecting stored states on the parameter $\Delta t$ for various values of other parameters. It can be concluded that, within the range from 0 to 1.5, variations do not have a significant impact on the probabilities, and PT formulas (20)–(23) correctly represent the dependence on the parameters.

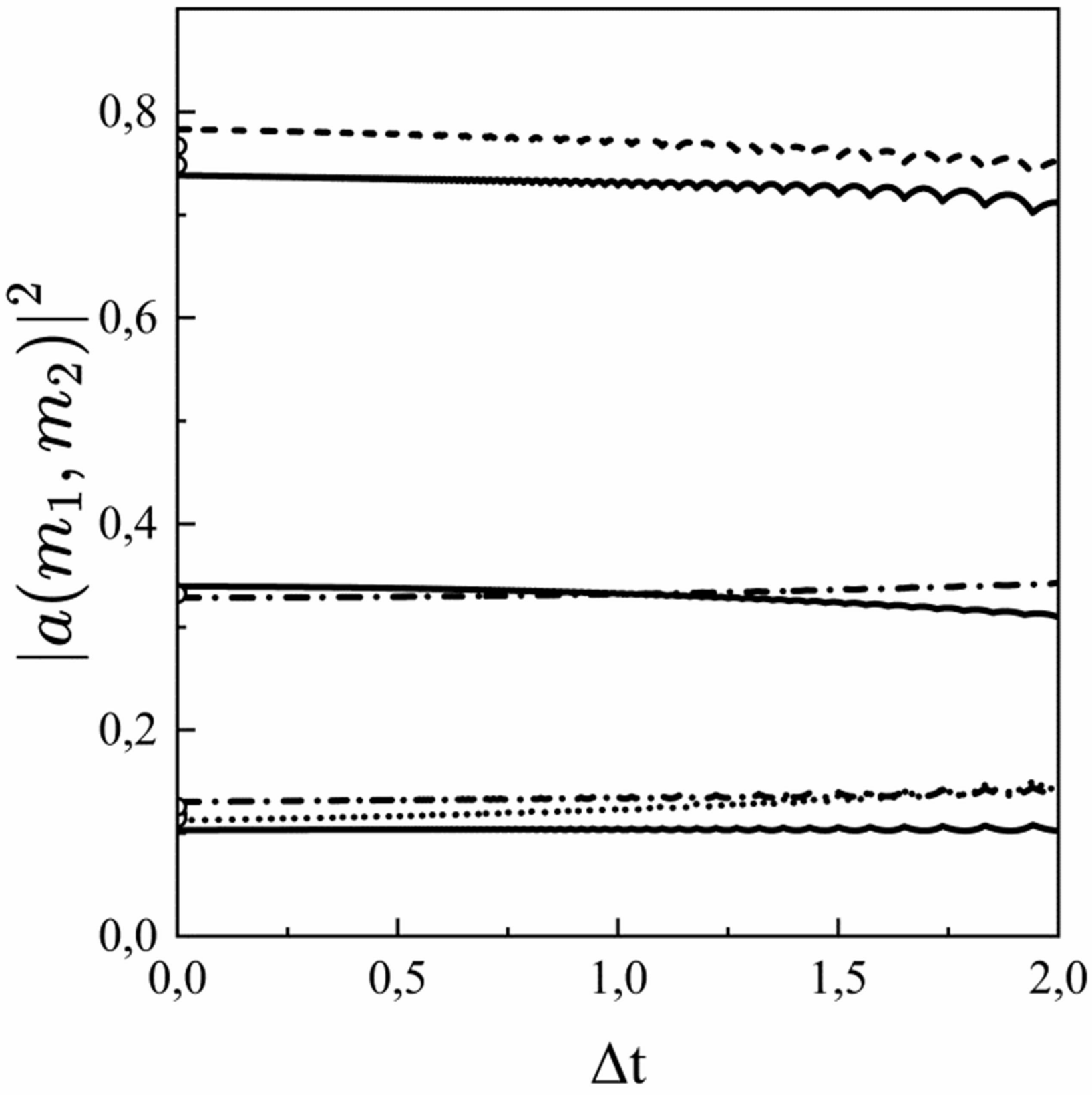

Fig.1. Probabilities of detecting stored states depending on $\Delta t$ under different conditions. The probabilities of detecting a state $|-1,-1\rangle$ are shown by solid lines. The probabilities of detecting a state $|0,1\rangle$ are shown by dashed lines. The probabilities of detecting a state $|1,0\rangle$ are shown by dot lines. The dashed-dotted lines show the probabilities for $|1,0\rangle$ and $|0,1\rangle$ in cases where states lines $|1,0\rangle$ and $|0,1\rangle$ coincide. The center of the figure shows the case without a hint at $\Gamma = 0$, $T = 50$ and $h = 0.249$. The two lines at the top correspond to two cases of recalled states: when recalling $|0,1\rangle$ (at $T = 33$, $h = 0.344$ and $\Gamma = 0.3$) and when recalling $|-1,-1\rangle$ (at $T = 33$, $h = 0.762$ and $\Gamma = 0.3$). The lower lines show the unevoked states in these same two cases. The circles at $\Delta t = 0$ show the PT result under the same conditions.

Figure 2 shows the dependences of the probabilities of detecting stored states on the total annealing time $T$. The results of numerical simulations show that an acceptable result can be obtained for times large or of the order of $T = 50$. Formulas PT (20)-(23) are applicable at $T\Gamma < 1.8$.

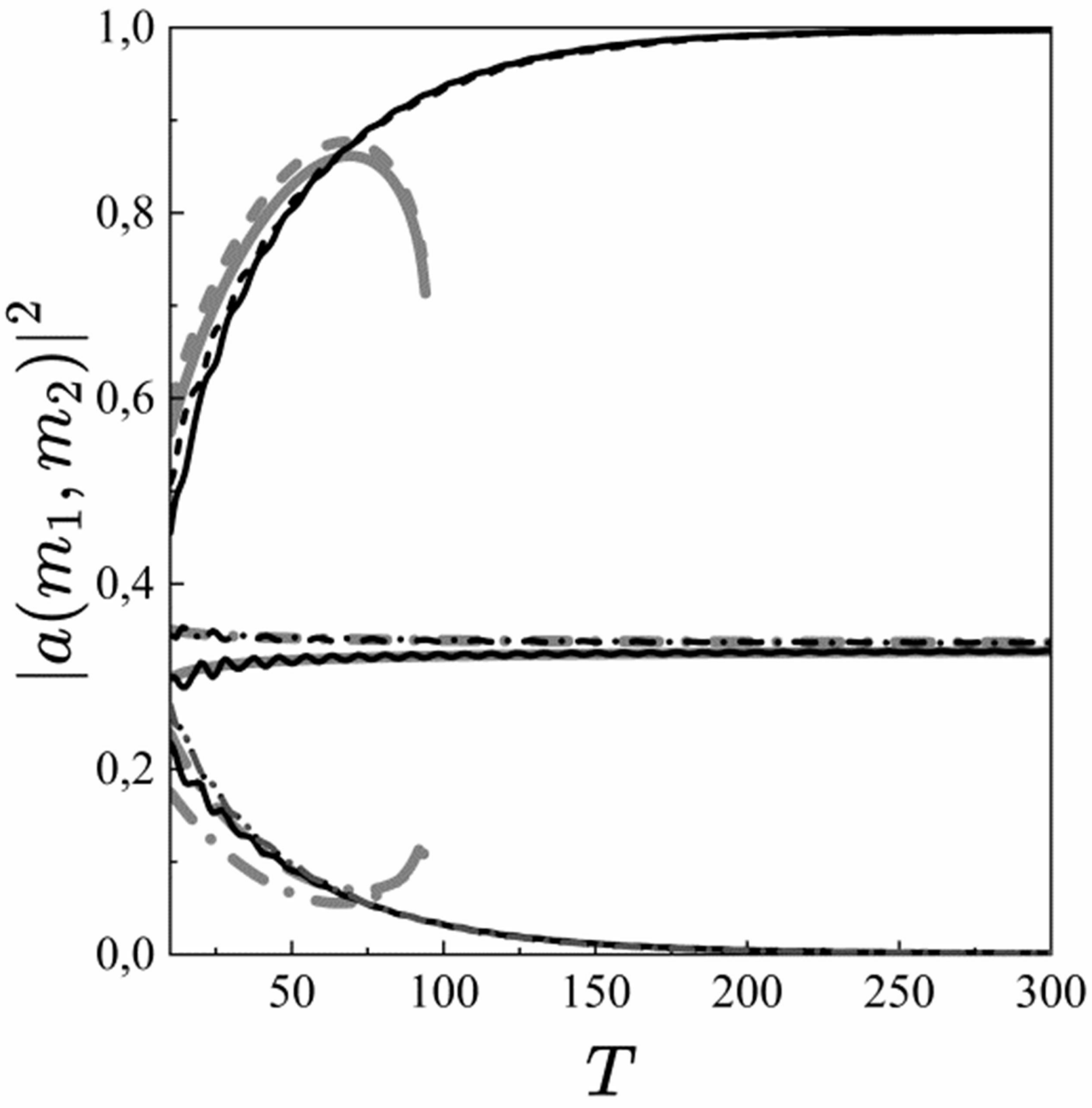

Fig. 2. Dependences of the probabilities of detecting stored states from $T$ the value of the total annealing time under different conditions The choice of line types for representing stored states is the same as in Fig. 1. The center of the figure shows the case without a hint at $\Gamma = 0$, $\Delta t = 1$ and $h = 1$. The two lines at the top correspond to two cases of recalled states: when recalling $|0,1\rangle$ (at $\Delta t = 1$, $h = 1$ and $\Gamma = 0.3$) and when recalling $|-1,-1\rangle$ (with $\Delta t = 1$, $h = 1$ and $\Gamma = 0.3$). The lower lines show the unevoked states in the same two cases. The thick gray lines show the corresponding results of perturbation theory.

Fig. 3 shows the dependences of the probabilities of detecting states on the magnitude of the transverse field $h$. It can be seen from the figure that from $h = 0.344$ to $h = 1$ an acceptable result can also be obtained. At lower fields, the ground state is not sufficiently separated by an energy gap from the other states and the adiabatic conditions are not met. For large fields, the Trotter-Suzuki formula for separating evolution operators gives a large error. In the same region $h > 0.3$, PT formulas work well. To understand the results for small fields, let us take the case $\Gamma = 0$, $h = 0$. In this case, the squares of the amplitudes of the eigenstates of the Hamiltonian $H_0$ do not change over time and are determined by the projection of the initial state onto this basis: $|a(0,1)|^2 = \frac{1}{8}$ and $|a(-1,-1)|^2 = \frac{1}{16}$. For PT we took [35] as the initial state a symmetric superposition of the stored states, therefore: $|a(1,0)|^2 = |a(-1,-1)|^2 = \frac{1}{3}$.

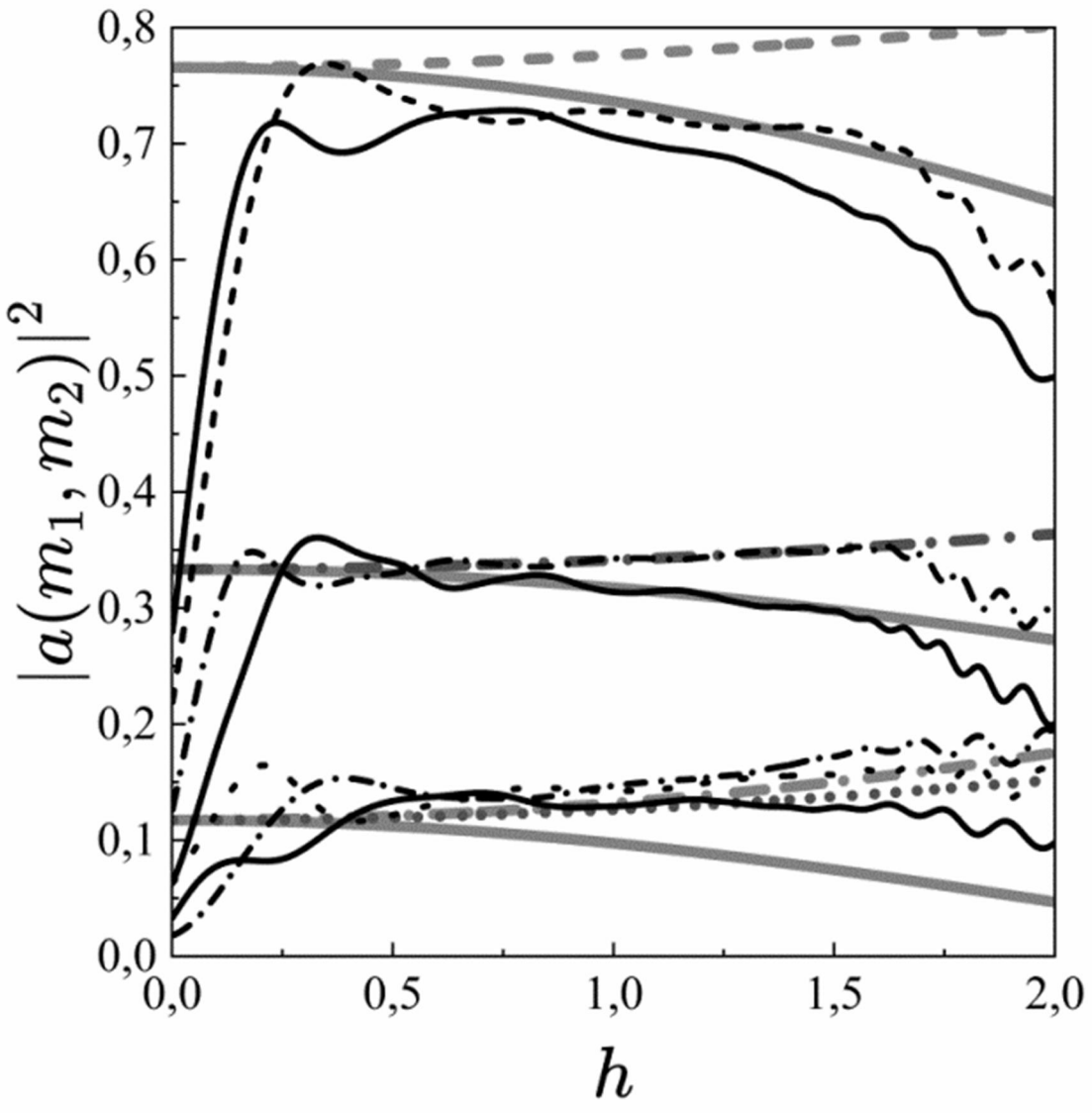

Fig.3. Dependences of the probabilities of detecting stored states on the magnitude of the transverse field $h$ under different conditions. The choice of line types for representing stored states is the same as in Fig. 2. The center of the figure shows the case without a hint for $\Gamma = 0$, $T = 50$ and $\Delta t = 1$. The two lines at the top correspond to two cases of recalled states: when recalling $|0,1\rangle$ (at $T = 33$, $\Delta t = 1$ and $\Gamma = 0.3$) and when recalling $|-1,-1\rangle$ (at $T = 33$, $\Delta t = 1$ and $\Gamma = 0.3$). The lower lines show the unevoked states in the same two cases.

Finally, Fig. 4 shows the dependences on the parameter $\Gamma$. It is evident that the probability of the extracted state increases rapidly. The PT formulas are applicable for $\Gamma < 0.4$, at $T = 33$.

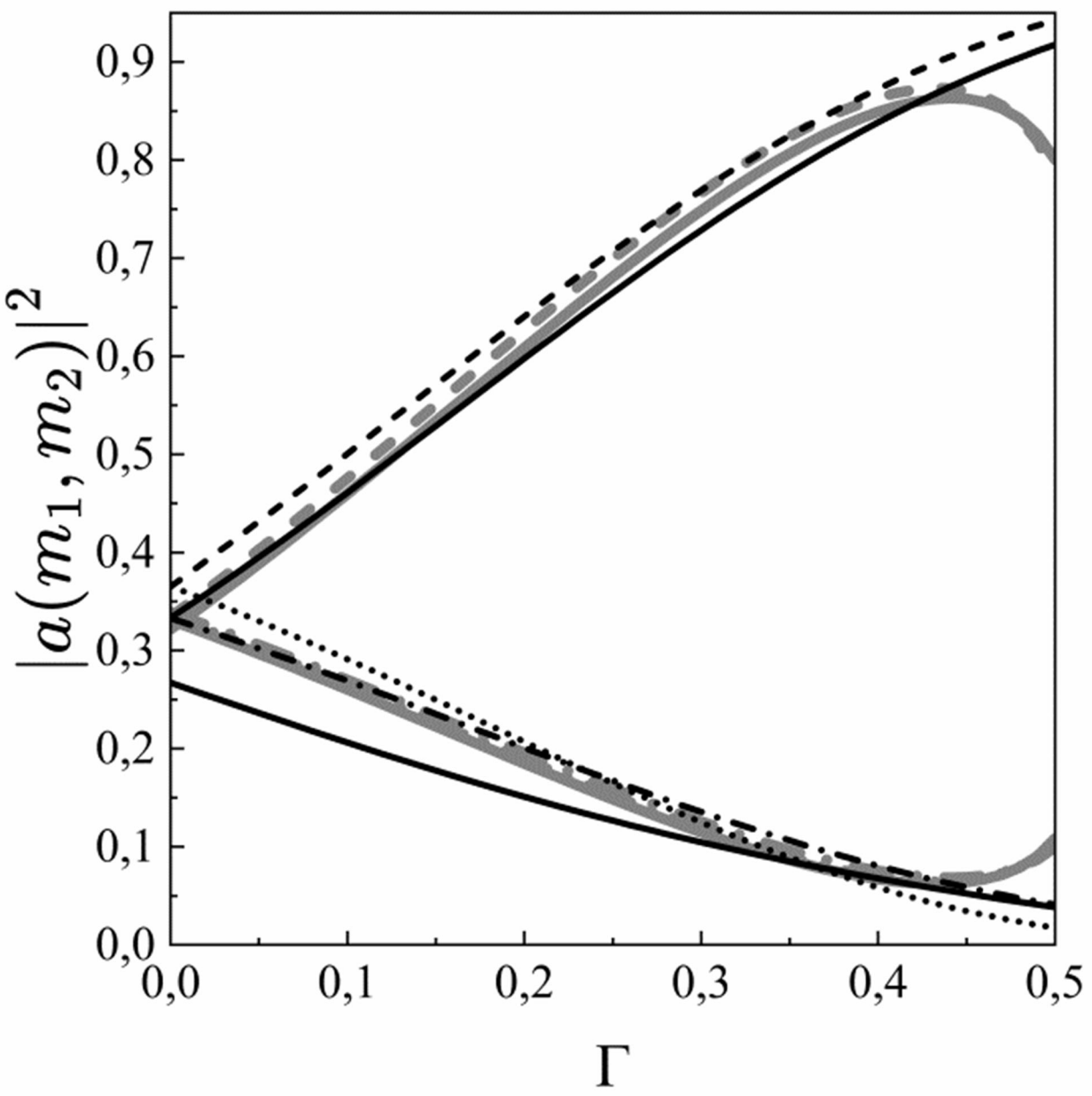

Fig.4. Dependences of the probabilities of detecting remembered states on the magnitude of the hint $\Gamma$ under different conditions. The choice of line types for representing stored states is the same as in Fig. 2. The two lines at the top correspond to two cases of recalled states: when recalling $|0,1\rangle$ (at $T = 33$, $\Delta t = 1$ and $h = 0.344$) and when recalling $|-1,-1\rangle$ (at $T = 33$, $\Delta t = 1$ and $\Gamma = 0.762$). The lower lines show the unevoked states in these same two cases.

# 4 Control of spin systems using RF and MW pulses

Now let's take a step toward implementing the solution to the problem on a real system. Let's consider an NV center in a diamond as such a system. As the first qutrit we take the electron triplet of the vacancy $S=1$, and as the second qutrit we take the nitrogen nucleus $^{14}N$ with spin $I=1$ [26, 27]. In this regard, we will change the designations. For the first qutrit the designations are $S^x$, $S^y$ and $S^z$, and for the second $I^x$, $I^y$ and $I^z$. This NV center is placed in a constant magnetic field of about 500 gauss, directed along the anisotropy axis. To control this system, it is influenced by means of selective electromagnetic field pulses tuned to a selected transition between the energy levels of the system. Each such pulse corresponds to the rotation operator given in the previous section. Such pulses are described by the following Hamiltonian:

$$
\begin{aligned}
&H_{pulse} = AS^zI^z + D\left(S^z\right)^2 + Q\left(I^z\right)^2 + \left(\omega_e - \omega_z\right)S^z + \left(\omega_n - \omega_z\right)I^z + \\
&+\gamma_e h_{pulse}\left(S^x\cos(\phi) + S^y\sin(\phi)\right) + \gamma_n h_{pulse}\left(I^x\cos(\phi) + I^y\sin(\phi)\right),
\end{aligned}
\tag{24}
$$

where $A$ is the hyperfine interaction, $D$ is the splitting in the absence of a field, is the quadrupole moment, $Q$ is the Zeiman (Larmor) frequency, $\omega_e\left(\omega_n\right)$ is the frequency of the applied pulse, is the pulse amplitude, $\omega_z$ is the pulse frequency, $\phi$ is the pulse phase, $\gamma_e\left(\gamma_n\right)$ are the gyromagnetic ratios of the nucleus and electron. The values of the constants are given in Table 1 [29].

Table 1. Values of the Hamiltonian constants (24)

| $A$ | $D$ | $Q$ | $\omega_e$ | $\omega_n$ | $\gamma_e$ | $\gamma_n$ |
|---|---|---|---|---|---|---|
| 2 MHz | 2870 MHz | -5 MHz | 1400 MHz | -0.15 MHz | 2.8024 MHz | -0.0003077 MHz |

Pulse selectivity is determined by the pulse frequency. Due to the large magnitude of the hyperfine interaction, we will use selective pulses in the system of two spins. The frequencies of allowed transitions with a change in the Z-projections of one of the spins by $\pm 1$ are given in Table 2.

Table 2. Frequencies of allowed transitions

| Electron triplet | Nucleus |
|---|---|
| $\omega^{1\leftrightarrow 4} = D + \omega_e + A$ | $\omega^{1\leftrightarrow 2} = A + Q + \omega_n$ |
| $\omega^{2\leftrightarrow 5} = D + \omega_e$ | $\omega^{2\leftrightarrow 3} = A - Q + \omega_n$ |
| $\omega^{3\leftrightarrow 6} = D + \omega_e - A$ | $\omega^{4\leftrightarrow 5} = Q + \omega_n$ |
| $\omega^{4\leftrightarrow 7} = \omega_e + A - D$ | $\omega^{5\leftrightarrow 6} = -Q + \omega_n$ |
| $\omega^{5\leftrightarrow 8} = -D + \omega_e$ | $\omega^{7\leftrightarrow 8} = -A + Q + \omega_n$ |
| $\omega^{6\leftrightarrow 9} = -D + \omega_e - A$ | $\omega^{8\leftrightarrow 9} = -A - Q + \omega_n$ |

The axis of rotation is determined by the phase $\varphi$ of the pulse: for rotation around the axis $Y$ $\varphi = \frac{\pi}{2}$ and $\varphi = \frac{3\pi}{2}$, and for rotation around the axis $X$ $\varphi = 0$ and $\phi = \pi$. To reduce the error caused by the phase shift, we will take the pulse duration $t_{pulse}$ as a multiple of $\frac{2\pi}{A}$, $\frac{2\pi}{Q}$, $\frac{2\pi}{D}$, $\frac{2\pi}{\omega_e}$ and $\frac{2\pi}{\omega_n}$ [25, 27]. Therefore, we take the pulse duration as $t_{pulse} = \frac{2\pi}{\omega_n}l$, where $l$ is an integer multiple of three. For the electron we take the integer $l_e$, and for the nucleus $l_n$. The rotation angle $\theta$ is related to the pulse duration and pulse amplitude by the following relationship:

$$
\theta = \sqrt{2}\gamma h_{pulse}t_{pulse}, \tag{25}
$$

from which we determine the amplitude of the pulse, where $\gamma$ is the gyromagnetic ratio of an electron or nitrogen depending on the object of application of the pulse.

Since the gyromagnetic ratio of the electron and nitrogen differ by several orders of magnitude, the duration of the pulses acting on the nuclear spin is 3-4 orders of magnitude greater than that of the electron. Therefore, the cross talk error from such pulses has its own specifics: it is, first of all, a phase shift during the evolution of electronic states, due to the non-resonant action of the RF field on the electron. To mitigate it, we use virtual $Z$ rotations [38, 39] and a small correction to the pulse duration, the values of which were selected numerically. Virtual $Z$ rotations are implemented as phase shifts of subsequent pulses (with the addition of the required global phase). As a parameter by which the correction of the selection of parameters was determined, we will take the following relationship [40]:

$$F = \frac{1}{9}\sqrt{\sum_i \sum_j \left|G_{ij} - P_{ij}\right|^2}, \tag{26}$$

where $G$ is the matrix of the desired rotation (14), and $P$ is the evolution matrix with Hamiltonian (24):

$$P = \exp\left[-it_{pulse}H_{pulse}\right]. \tag{27}$$

Formula (27) is substituted into sequence (13). In addition to virtual $Z$ rotations, we use a small correction to the pulse duration $\tau$ [27]:

$$\begin{aligned}
&\exp\left[-i\left(t_{pulse}+\tau\right)H\right]\left\{\theta^{1\leftrightarrow 2}\right\}_z^{1\leftrightarrow 2}\left\{\theta^{2\leftrightarrow 3}\right\}_z^{2\leftrightarrow 3}\left\{\theta^{4\leftrightarrow 5}\right\}_z^{4\leftrightarrow 5}\left\{\theta^{5\leftrightarrow 6}\right\}_z^{5\leftrightarrow 6}\left\{\theta^{7\leftrightarrow 8}\right\}_z^{7\leftrightarrow 8}\times \\
&\times\left\{\theta^{8\leftrightarrow 9}\right\}_z^{8\leftrightarrow 9}\left\{\theta^{1\leftrightarrow 4}\right\}_z^{1\leftrightarrow 4}\left\{\theta^{2\leftrightarrow 5}\right\}_z^{2\leftrightarrow 5}\left\{\theta^{3\leftrightarrow 6}\right\}_z^{3\leftrightarrow 6}\left\{\theta^{4\leftrightarrow 7}\right\}_z^{4\leftrightarrow 7}\left\{\theta^{5\leftrightarrow 8}\right\}_z^{5\leftrightarrow 8}\left\{\theta^{6\leftrightarrow 9}\right\}_z^{6\leftrightarrow 9}.
\end{aligned} \tag{28}$$

The results are shown in Table 3.

Table 3. Table of parameters for setting transition pulses at pulse duration $t_{pulse} = \dfrac{2\pi}{\omega_n}\times 3\times 10^4$.

| Parameters | Transitions | | | | |
|---|---|---|---|---|---|
| | $8 \leftrightarrow 9$ | $7 \leftrightarrow 8$ | $4 \leftrightarrow 5$ | $4 \leftrightarrow 5$ | |
| $\theta$ | $-\pi$ | $-\pi$ | $-\pi$ | $-\frac{\pi}{2}$ | $\frac{\pi}{2}$ |
| $\varphi$ | $\frac{3\pi}{2}$ | $\frac{3\pi}{2}$ | $\frac{\pi}{2}$ | 0 | $\pi$ |
| $\tau$ | 0.148768 | 0 | 0 | 0 | 0 |
| $\theta^{1\leftrightarrow 2}$ | 1.27674325441889 | 0 | 0 | 0 | |
| $\theta^{2\leftrightarrow 3}$ | 0.767805244537346 | 0 | 0 | 0 | |
| $\theta^{4\leftrightarrow 5}$ | 2.56228296826783 | 0.122383883413244 | 0 | 0 | |
| $\theta^{5\leftrightarrow 6}$ | 0.97892027085858 | 0.014489025318351 | 0 | 0 | |
| $\theta^{7\leftrightarrow 8}$ | 4.51635359880068 | 6.170087971650355 | 0 | 0 | |
| $\theta^{8\leftrightarrow 9}$ | 1.53938040025899 | 0 | 0 | 0 | |
| $\theta^{1\leftrightarrow 4}$ | 0 | 0 | 0 | 0 | |
| $\theta^{2\leftrightarrow 5}$ | 0 | 0 | 0 | 0 | |
| $\theta^{3\leftrightarrow 6}$ | 1.46900872481858 | 0 | 0 | 0 | |
| $\theta^{4\leftrightarrow 7}$ | 0.136973439696515 | 0.14451326206513 | 0.257610597594363 | 0.257610597594363 | |
| $\theta^{5\leftrightarrow 8}$ | 1.90254851101397 | 0.365756783101538 | 0.257610597594363 | 0.065118932523609 | |
| $\theta^{6\leftrightarrow 9}$ | 3.34768113166528 | 0.272087056542105 | 0.257610597594363 | 0.065043534299923 | |
| $F$ | 0.003150460943946 | 0.009020309625804 | 0.00898741025332 | 0.002252438209522 | |

In formula (13) we used ideal non-selective rotation operators appearing in the effective Hamiltonian (5). Now we will express them through selective pulses of a real system. After substituting the initial Hamiltonian $H_{initial}$, we divide the evolution operator into two factors:

$$\exp\left[-\frac{i\Delta t(1-s)}{2}H_{initial}\right] = \exp\left[i\theta S^x\right]\exp\left[i\theta I^x\right], \tag{29}$$

where $\theta = \dfrac{\Delta t(1-s)h}{2}$ is non selective rotation angle. Non-selective pulses of a separate three-level system are realized by simultaneously switching on two selective pulses tuned to different frequencies of two adjacent transitions, but with the same amplitude and phase shift [41]. If in our two-spin system one spin with a certain orientation of the other is considered as such a system, then each factor of formula (29) will be obtained as a combination of three non-selective rotations:

$$\begin{aligned}
&\exp\left[i\Delta t(1-s)hS^x\right] = \{\theta\}_x^{1\leftrightarrow 4\leftrightarrow 7}\{\theta\}_x^{2\leftrightarrow 5\leftrightarrow 8}\{\theta\}_x^{3\leftrightarrow 6\leftrightarrow 9}, \\
&\exp\left[i\Delta t(1-s)hI^x\right] = \{\theta\}_x^{1\leftrightarrow 2\leftrightarrow 3}\{\theta\}_x^{4\leftrightarrow 5\leftrightarrow 6}\{\theta\}_x^{7\leftrightarrow 8\leftrightarrow 9}.
\end{aligned} \tag{30}$$

As a result, to describe non-selective rotation operators in a generalized rotating coordinate system [41], we obtain the following Hamiltonian:

$$H_{NSP} = \begin{vmatrix}
D_1 & M_1 & 0 & M_3 & 0 & 0 & 0 & 0 & 0 \\
M_2 & D_2 & M_1 & 0 & M_3 & 0 & 0 & 0 & 0 \\
0 & M_2 & D_3 & 0 & 0 & M_3 & 0 & 0 & 0 \\
M_4 & 0 & 0 & D_4 & M_1 & 0 & M_3 & 0 & 0 \\
0 & M_4 & 0 & M_2 & D_5 & M_1 & 0 & M_3 & 0 \\
0 & 0 & M_4 & 0 & M_2 & D_6 & 0 & 0 & M_3 \\
0 & 0 & 0 & M_4 & 0 & 0 & D_7 & M_1 & 0 \\
0 & 0 & 0 & 0 & M_4 & 0 & M_2 & D_8 & M_1 \\
0 & 0 & 0 & 0 & 0 & M_4 & 0 & M_2 & D_9
\end{vmatrix}, \tag{31}$$

where $M_1 = \dfrac{\gamma_n h_{pulse} e^{-i\varphi}}{\sqrt{2}}$, $M_2 = \dfrac{\gamma_n h_{pulse} e^{i\varphi}}{\sqrt{2}}$, $M_3 = \dfrac{\gamma_e h_{pulse} e^{-i\varphi}}{\sqrt{2}}$ and $M_4 = \dfrac{\gamma_e h_{pulse} e^{i\varphi}}{\sqrt{2}}$. The values of the parameters $D_1$, $D_2$, $D_3$, $D_4$, $D_5$, $D_6$, $D_7$, $D_8$ and $D_9$ are given in Table 4. For non-selective pulses, the pulse duration is also determined by the relation $t_{pulse} = \dfrac{2\pi}{\omega_n} l$, and the rotation angle is related to the amplitude and duration of the pulses by the following relation:

$$\theta = \gamma h_{pulse} t_{pulse}. \tag{32}$$

Similar to the case of selective rotations of the gyromagnetic ratio value and the pulse duration are selected based on the object of the pulse action.

Table 4. The value of the diagonal elements of formula (31) for various non-selective rotations

| | Non-selective rotation transitions | | | | | |
|---|---|---|---|---|---|---|
| | $1\leftrightarrow 2\leftrightarrow 3$ | $4\leftrightarrow 5\leftrightarrow 6$ | $7\leftrightarrow 8\leftrightarrow 9$ | $1\leftrightarrow 4\leftrightarrow 7$ | $2\leftrightarrow 5\leftrightarrow 8$ | $3\leftrightarrow 6\leftrightarrow 9$ |
| $D_1$ | $D+\omega_e$ | $\omega_e-\omega_n+A+$<br>$+D-Q$ | $\omega_e-2\omega_n+4A+$<br>$+D-2Q$ | $Q+\omega_n$ | $-\omega_e+\omega_n+A-$<br>$-D+Q$ | $-2\omega_e+\omega_n+4A+$<br>$+Q$ |
| $D_2$ | $\omega_e+D$ | $\omega_e+D-Q-$<br>$-\omega_n$ | $\omega_e+D+2A-$<br>$-2Q-2\omega_n$ | $\omega_e+D$ | 0 | $-\omega_e-D+2A$ |
| $D_3$ | $D+\omega_e$ | $\omega_e-\omega_n-A+$<br>$+D+Q$ | $\omega_e-2\omega_n+D$ | $2\omega_e-\omega_n+2D+$<br>$+Q$ | $\omega_e-\omega_n-A+$<br>$+D+Q$ | $-\omega_n+Q$ |
| $D_4$ | $-Q+\omega_n$ | 0 | $-\omega_n-Q+2A$ | $\omega_n+Q$ | $\omega_n+W-D-$<br>$-\omega_e$ | $\omega_n+Q-2D-$<br>$-2\omega_e+2A$ |
| $D_5$ | $\omega^{2\leftrightarrow 3}$ | 0 | $\omega^{7\leftrightarrow 8}$ | $\omega^{1\leftrightarrow 4}$ | 0 | $-\omega^{3\leftrightarrow 6}$ |
| $D_6$ | $\omega_n-Q+2A$ | 0 | $-\omega_n+Q$ | $-\omega_n+Q+2D+$<br>$+2\omega_e+2A$ | $-\omega_n+Q-D+$<br>$+\omega_e$ | $-\omega_n+Q$ |
| $D_7$ | $-\omega_e+\omega_n-A+$<br>$+D-Q$ | $-\omega_e+\omega_n-A+$<br>$+D+Q$ | $-\omega_e+D$ | $Q+\omega_n$ | $-\omega_e+\omega_n-A+$<br>$+D+Q$ | $-2\omega_e+\omega_n+Q$ |
| $D_8$ | $-\omega_e+D+2A-$<br>$-2Q-2\omega_n$ | $-\omega_e+D+Q+$<br>$+\omega_n$ | $-\omega_e+D$ | $\omega_e+D+2A$ | 0 | $-\omega_e+D$ |
| $D_9$ | $-\omega_e+2\omega_n+4A+$<br>$+D-2Q$ | $-\omega_e+\omega_n+A+$<br>$+D+Q$ | $-\omega_e+D$ | $2\omega_e-\omega_n+4A+$<br>$+2D+Q$ | $\omega_e-\omega_n+A+$<br>$+D+Q$ | $-\omega_n+Q$ |

# 4 Conclusion

In this work, we proposed sequences of selective rotation operators for the implementation of the associative memory algorithm, as well as a scheme for generating selective pulses of RF and MW fields for NV centers in diamond. Due to the strong hyperfine interaction, individual control of spins is impossible; therefore, within the framework we have chosen, we must rely on control of the system via allowed transitions within the two-spin system itself. The control of electron triplet spin in the NV center vacancy is quite simple due to its high gyromagnetic ratio. In contrast, controlling the nitrogen nucleus spin is associated with significant difficulties for the same reason: its low gyromagnetic ratio requires either the use of a strong field or the use of pulses of very long duration. We have so far succeeded in reducing the cross-talk error by using virtual Z-rotations whose parameters were determined through numerical optimization; however, further modeling and analytical evaluation are required. In addition, the presence of a strong hyperfine interaction leads to the fact that in order to perform a non-selective pulse, it is necessary to simultaneously apply six selective pulses, which should act on different (adjacent) transitions of each qutrit. We are currently working on the transition from rectangular pulses to pulses whose shape is determined by a numerical optimization method [42, 43].

The study was supported by a grant from the Russian Science Foundation No. 25-22-00750, https://rscf.ru/en/project/25-22-00750/.